\documentclass[preprint,12pt]{elsarticle}

\usepackage{graphicx}
\usepackage{subcaption}
\usepackage{verbatim}
\usepackage{listings}
\usepackage{tabularx}
\usepackage{xcolor}
\usepackage{hyperref}
\usepackage{amsmath}
\journal{Communications in Nonlinear Science and Numerical Simulation}
\begin{document}
\begin{frontmatter}

\title{AnalyticalBilliards 1.0: An event-driven CPU--GPU framework for simulating billiards under uniform acceleration}

\author[icmc]{Andr\'e Farinha B\'osio\corref{cor1}}
\ead{farinha96br@gmail.com}
\cortext[cor1]{Corresponding author}
\author[ifusp]{Pedro Haerter}
\author[icmc]{Hermes Senger}
\author[unesp]{Edson Denis Leonel}

\affiliation[icmc]{organization={Instituto de Ci\^encias Matem\'aticas e de Computa\c{c}\~ao, University of S\~ao Paulo},
            addressline={Avenida Trabalhador S\~ao-carlense, 400},
            city={S\~ao Carlos},
            postcode={13566-590},
            state={SP},
            country={Brazil}}

\affiliation[unesp]{organization={Department of Physics, S\~ao Paulo State University (UNESP)},
            addressline={Avenida 24A, 1515},
            city={Rio Claro},
            postcode={13506-900},
            state={SP},
            country={Brazil}}

\affiliation[ifusp]{organization={Institute of Physics, University of S\~ao Paulo},
            addressline={Rua do Mat\~ao, 1371},
            city={S\~ao Paulo},
            postcode={05508-090},
            state={SP},
            country={Brazil}}

\begin{abstract}
In this work we introduce AnalyticalBilliards, an event-driven library for two-dimensional billiards with particles subject to constant acceleration. Free flight trajectories are evaluated analytically, and candidate collision times are computed numerically from polynomials of degree at most four, without conventional time stepping between collisions. Users define the objects, escape regions and portal boundaries through a Python interface with lines, segments, ellipses and elliptical arcs, and a C++ kernel is generated, allowing serial and multicore CPU execution, as well as GPU offloading. We demonstrate this framework with three examples: a simple gravitational circular billiard, an escape-basin computation involving approximately $3.3\times10^6$ initial conditions, and a diffusion process in a periodic Lorentz gas. On the tested machine, the GPU escape-basin calculation took 232~s, and the finite-time diffusion estimates differed from published reference values by at most 4\% over the reported parameter range. The library is designed so that CPU and GPU runs give bitwise-identical results.

\end{abstract}


\end{frontmatter}

\section{Introduction}

Billiard dynamics describes the motion of a point particle that suffers specular reflection at some boundary \cite{birkhoffDynamicalSystems1966,chernovChaoticBilliards2006}. Depending on the geometry, force field and initial conditions, billiards can exhibit integrable, mixed or chaotic dynamics \cite{arnoldErgodicProblemsClassical1989,dullinLinearStabilityBilliards1998}. The simple mechanical formulation makes them useful in studies of ergodic processes, mixing and transport \cite{borgonoviDiffusionLocalizationChaotic1996,firmbachThreedimensionalBilliardsVisualization2018,sinai1970,bunimovich1979}, with applications in optical cavities and waveguides \cite{nockelStone1997,caoWiersig2015}, acoustics \cite{tanner2007}, quantum chaos \cite{bohigas1984,stockmannStein1990,stockmann1999,gutzwiller1990} and diffusion \cite{dettmann2014,klagesDellago2000,machtaZwanzig1983}.

In the absence of external forces, circular, elliptic and rectangular billiards are integrable \cite{berry1981,tabachnikov2005}. Polygonal tables may exhibit pseudointegrable dynamics \cite{gutkin1996}. Dispersing boundaries, such as in the Sinai billiards \cite{sinai1970}, and suitable focusing boundaries, as in stadium billiards \cite{bunimovich1979}, can generate chaotic dynamics. Geometric deformations may introduce coexistence between regular and chaotic regions \cite{berry1981}. Billiards may be studied through the continuous-time flow or through the collision-to-collision map, usually expressed in boundary coordinates such as arclength and tangential momentum \cite{birkhoffDynamicalSystems1966,chernovChaoticBilliards2006,tabachnikov2005}.

In the literature, some types of problems stand out. Open billiards allow particles to escape through designated openings, where escape rates and the basins associated with individual openings can reveal complex boundary structures \cite{altmann2013,schneider2002,sanjuan2003,rolimSales2024,aguirre2009,altmannTel2009}. Periodic billiards such as the Lorentz gas allow transport across a repeated pattern (or unit cell) and provide models for diffusion \cite{dettmann2014,klagesDellago2000,machtaZwanzig1983}. Finally, under uniform gravity, the trajectory between elastic reflections is parabolic, and the dynamics depends mainly on the table geometry and particle energy \cite{lehtihet1986,richter1990,korschLang1991,daCosta2015,haerter2026}. 

High-resolution escape basins and transport evaluations may require millions of initial conditions and long simulation times \cite{haerter2026,rolimSales2024,aguirre2009}. In this context, general-purpose integrators, such as Runge--Kutta and symplectic integration schemes \cite{Hairer1993,Butcher2016,Hairer2006,Yoshida1990}, are useful when the free-flight equations cannot be solved analytically, for instance with variable forces. However, for billiards with constant acceleration, the flight is known explicitly. Numerical work can be focused on locating intersections between this trajectory and the boundary instead of advancing it through small time steps, greatly improving execution times. For the collision objects considered here, the intersection times are roots of polynomial equations of degree at most four. 

Existing tools for the study of billiards, notably DynamicalBilliards.jl \cite{Datseris2017}, already support particle simulations with collisions for a good variety of geometries, but only for straight-line and magnetic (circular) trajectories. However, there is a lack of optimized libraries that use root finding to integrate billiards under gravity and that can run on GPUs. In AnalyticalBilliards\footnote{Available at \url{https://github.com/Farinha96br/AnalyticBilliard}}, the most complex collisions are between a parabolic flight and an ellipse, so the collision times are the roots of fourth-degree polynomials. GPU execution does not compromise reproducibility: the different backends generate bitwise-identical time series, which is essential when studying dynamical systems that are sensitive to initial conditions.

Here we present the library with some examples: gravitational motion in a circular billiard, an escape-basin computation using the GPU, and Lorentz-gas diffusion; performance measurements quantify when CPU or GPU execution is advantageous. 

The remainder of the article is organized as follows. Section~\ref{sec:design} describes the scene representation and implementation. Section~\ref{sec:examples} presents three applications. Section~\ref{sec:benchmarks} reports benchmarks on desktop hardware. Section~\ref{sec:next} discusses possible extensions, and Section~\ref{sec:conclusions} summarizes the findings and limitations.

\section{Design and internal structure}\label{sec:design}

\subsection{Design goals}

Three goals guided the library design. First, usability: with a Python front-end and a scene-description approach, it is very easy to define different billiard tables. Lines and ellipses are very commonly used, either alone or in composition \cite{gutkin1996,sinai1970,bunimovich1979,berry1981,tabachnikov2005,chernovChaoticBilliards2006}. 

Second, parallelization: independent particles can be simulated concurrently, allowing the parallel evaluation of large ensembles such as those used in escape-basin and diffusion studies. 

Third, portability and reproducibility: a common C++ implementation is used with serial, OpenMP CPU and OpenMP-offloaded GPU backends \cite{OpenMP2021}. The objective is reproducible, bitwise-identical behavior across all platforms, so that chaotic orbits simulated on different backends can be compared accurately.

\subsection{Scene description}\label{sec:scene}

 A billiard is defined through a \texttt{Scene} containing the acceleration $g$ and geometric objects. Each object has a shape (\texttt{Line}, \texttt{LineSegment}, \texttt{Ellipse} or \texttt{EllipseArc}) and an interaction role:
\begin{itemize}
  \item \texttt{solidObjects} are walls, on which the particle is reflected specularly;
  \item \texttt{Portal} objects move a particle that reaches an entry segment to the matching point on an exit segment;
  \item \texttt{basins} are labelled absorbing objects that terminate a trajectory and record the associated label.
\end{itemize}

Geometric primitives are shared by reflecting and absorbing objects; line segments can also define portals. The same intersection routines are reused for these roles, while the collision response depends on the assigned role.

A compiled scene provides three operations. \texttt{recordWithIterations} stores requested states, such as position and/or velocity, at collision and portal-crossing events; recorded events are stored in $N\times (M+1)$ arrays, with $M$ iterations, plus the initial condition and $N$ particles. A trajectory that stops early, either due to a collision with an escape basin or due to a lack of objects in its path (like a free fall over an edge), fills only its first rows, and the rest stay zeroed. The \texttt{recordWithTime} method returns trajectories at prescribed times $t=0,\Delta t,\ldots$. Finally, \texttt{getBasins} simulates the trajectories until absorption, or until a specified time or iteration limit is reached. The first two return a \texttt{Record} object; the third returns an \texttt{Escape} object.

\subsection{Free flight and collision times}\label{sec:intersections}

Between collisions, the state of a particle $(x, y, v_x, v_y)$ subject to a constant downward force, in this case gravity, evolves as \cite{nussenzveig2013curso}

\begin{equation}
    x(t) = x + v_x t, \quad y(t) = y + v_y t - \frac{g}{2} t^2, \quad
    v_x(t) = v_x, \quad v_y(t) = v_y - g t.
    \label{eq:flight}
\end{equation}

Any constant acceleration vector can be aligned with $-y$ by a rotation of the coordinate system. Our current implementation uses a scalar acceleration $g$ by convention.

Substitution into the equation of a boundary object gives a polynomial in the flight time $t$, with degrees given in Table \ref{tab:hit}. For each object, the algorithm selects the smallest real root with $t>\tau$ whose intersection point lies on that object. The threshold $\tau$ (\texttt{deadTime}, $10^{-9}$ by default) keeps the collision just processed from being used; two collisions less than $\tau$ apart are merged into one event. The system, or $\tau$, can be rescaled to match some physical dimension.

\begin{table}[h!]
    \centering
    \begin{tabular}{llccl}
        & & \multicolumn{2}{l}{Degree} & \\
        Object & Equation & $g \neq 0$ & $g = 0$ & Root kept \\
        \hline
        \texttt{Line}        & $ax + by + c = 0$       & 2 & 1 & anywhere \\
        \texttt{LineSegment} & its supporting line     & 2 & 1 & between end points \\
        \texttt{Ellipse}     & $u^2/a^2 + v^2/b^2 = 1$ & 4 & 2 & anywhere \\
        \texttt{EllipseArc}  & as \texttt{Ellipse}     & 4 & 2 & between $\varphi_0$ and $\varphi_1$ \\
        \hline
    \end{tabular}
    \caption{Polynomial degree for each object. In the local ellipse coordinates $(u,v)$, free-flight coordinates are at most quadratic in $t$, so the intersection equation is at most quartic.}
    \label{tab:hit}
\end{table}

The simpler quadratic $At^2 + Bt + C = 0$ is solved in closed form with

\begin{equation}
    q = -\frac{1}{2}\left(B + \mathrm{sign}(B)\sqrt{B^2 - 4AC}\right), \qquad
    t_1 = \frac{q}{A}, \quad t_2 = \frac{C}{q},
\end{equation}

where $\mathrm{sign}(0)=1$. Taking the sign of $B$ avoids cancellation between $B$ and the square root. If $A=0$ the equation is linear and $t=-C/B$; if $B^2-4AC<0$ there is no collision; and if $q=0$, which happens only when $C=0$, the roots are $0$ and $-B/A$.

The quartic $P(t)$ is not solved in closed form, for reasons of precision. Instead, the roots of its second derivative, a quadratic, split the time axis into intervals on which the cubic $P'$ is monotonic, so each interval holds at most one critical point of $P$. Between consecutive critical points $P$ is also monotonic, and it has a root only where it changes sign. The root is then found using Newton's method. It is important to note that these iterations only refine the root of the polynomial and do not advance the particle in time, and the number of steps is small.

\subsection{One iteration}\label{sec:step}

\begin{figure}[h!]
\centering
\includegraphics{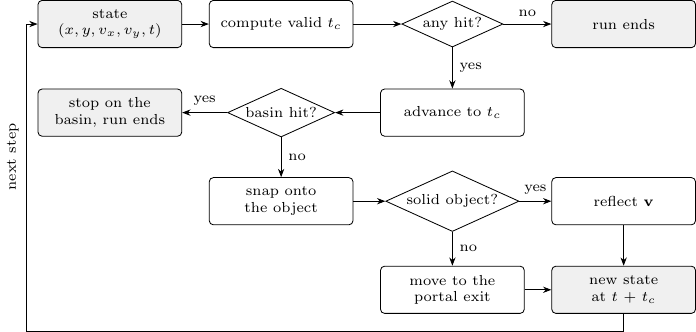}
\caption{Sequence of one collision event, following priority: absorbing regions, reflecting boundaries and then portals.}
\label{fig:step}
\end{figure}

During one iteration the state $(x,y,v_x,v_y,t)$ of one particle is changed into a new one, following the diagram in Figure \ref{fig:step}. The kernel computes the next hit time of every object and keeps the earliest one, $t_c$; if there is no hit, the particle flies freely and the run ends. Otherwise, the particle is advanced to $t_c$, and the objects hit within $\tau$ of $t_c$ are handled; for a solid object, the particle is snapped onto its surface. A run that reaches a basin ends with the particle placed on the basin's surface. Next, the velocity is reflected on every wall reached at $t_c$.

Portals are the last kind of object to be checked for collision. Given that $(\mathbf{a}_0, \hat{\mathbf{t}}_a, \hat{\mathbf{n}}_a)$ are the first end point, tangent and normal of the entry, and $(\mathbf{b}_0, \hat{\mathbf{t}}_b, \hat{\mathbf{n}}_b)$ the same for the exit, and $s_t, s_n \in \{+1, -1\}$ are parameters that modify the velocity direction during the translation, the new position and velocity are given by

\begin{equation}
    \ell = (\mathbf{r} - \mathbf{a}_0)\cdot\hat{\mathbf{t}}_a, \quad
    \mathbf{r}' = \mathbf{b}_0 + \ell\,\hat{\mathbf{t}}_b, \quad
    \mathbf{v}' = s_t(\mathbf{v}\cdot\hat{\mathbf{t}}_a)\,\hat{\mathbf{t}}_b
                + s_n(\mathbf{v}\cdot\hat{\mathbf{n}}_a)\,\hat{\mathbf{n}}_b .
\end{equation}

Here $\mathbf{r}$ and $\mathbf{v}$ are the position and velocity at the entry, and $\mathbf{r}'$, $\mathbf{v}'$ those at the exit. The tangent $\hat{\mathbf{t}}$ is the vector that points from the first to the second end point of a line segment that defines the portal; $\hat{\mathbf{n}}$ is the normal vector of the portal, following the right-hand convention. The particle reappears at the same distance $\ell$ along the exit, relative to its first end point, with the same speed magnitude.

For a portal that changes the vertical position by $\Delta y$, the mechanical energy $E=|\mathbf v|^2/2+gy$ changes by $\Delta E=g\Delta y$. Consequently, vertical portal translations under nonzero gravity lead to an increase or decrease of energy per iteration.

\subsection{Implementation}\label{sec:implementation}

\begin{figure}[h]
\centering
\includegraphics{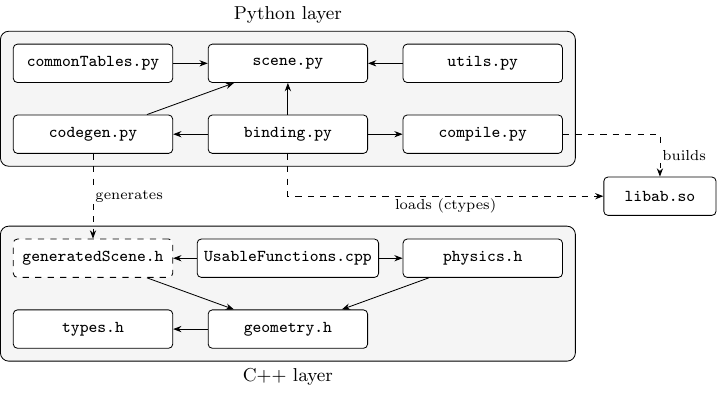}
\caption{Modules of the package and their dependencies. Solid arrows: imports and includes. Dashed: \texttt{codegen.py} generates the only scene dependent source, \texttt{compile.py} compiles the C++ layer into \texttt{libab.so}, and \texttt{binding.py} loads it.}
\label{fig:layers}
\end{figure}

The package has two layers, as illustrated in Figure~\ref{fig:layers}. The Python layer is the front-end, where the user describes the scenes and launches the simulations. It also generates and loads the C++ layer, which holds the physics and runs in parallel. Both layers check their inputs: the Python layer validates every shape before code generation, and the C++ layer checks the parameters when it builds the objects. The core of the C++ layer is written once, and the only scene dependent part is the generated header that lists the objects. The fixed sources are organized as: \texttt{types.h}, the basic types and constants; \texttt{geometry.h}, with root solvers and, for each shape, intersection solvers, surface normal and the projection of a point onto the surface; \texttt{physics.h}, the collision handling and the step from one event to the next; and \texttt{UsableFunctions.cpp}, with the parallel loops called from Python through the generated shared library.

The parallelization is done over trajectories: since the scene is static and the particles are non-interacting, the problem is highly parallel.

\begin{figure}[h!]
\centering
\includegraphics{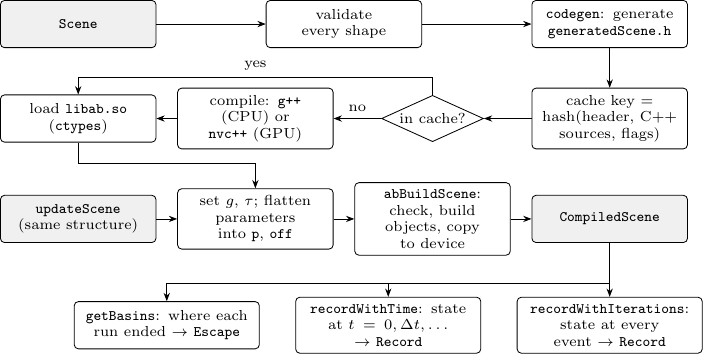}
\caption{Scene compilation and reuse. \texttt{updateScene} changes runtime parameters without recompilation when the structure remains unchanged.}
\label{fig:compile}
\end{figure}

Figure \ref{fig:compile} summarizes the compilation and execution process. The generated header has the ordered structure of the scene, where object parameters are read at runtime from a flat array \texttt{p} using object offsets \texttt{off}, then the selected compiler builds the shared library, either with \texttt{g++} or \texttt{nvc++} depending on the selected backend. The scene's header and shared library are cached using a hash of the generated header, C++ sources and compiler flags, so scenes with the same object structure can reuse a compiled binary.

A scene needs to be compiled again only when objects are added or removed, that is, when the header hash changes. Modifying just a constant, such as moving a wall, resizing an ellipse, changing gravity or relocating a basin, is a single call to \texttt{updateScene}, which re-enters the flowchart at the parameter step. This makes parameter sweeps cheap, as recompilation does not happen.

CPU-GPU reproducibility is supported by explicitly setting some compiler options: fused multiply--add (FMA) contraction is disabled with \texttt{-ffp-contract=off} for \texttt{g++} and \texttt{-Kieee} and \texttt{-Mnofma} for \texttt{nvc++}. The kernel is also designed around basic arithmetic operations and square roots \cite{IEEE754,Goldberg1991}, while trigonometric quantities required by scene geometry are precomputed during initialization. When the simulation runs on the GPU, the CPU stays idle, taking load only during data transfers.

\section{Usage and examples}
\label{sec:examples}

In this section, we show the usage of the interface through three examples: the gravitational circular billiard shows the basic workflow; a two-exit gravitational billiard demonstrates many-trajectory escape-basin calculations with the GPU backend; and a periodic Lorentz gas provides an independent reference for a finite-time diffusion estimate \cite{klagesDellago2000}. All examples use dimensionless units with unit particle mass.

\subsection{Gravitational billiard in a circle}\label{sec:circle}

The first example considers particles in a circular billiard of unit radius under uniform gravity \cite{daCosta2015,haerter2026}. The following script defines the scene and simulates three initial conditions.

\begin{lstlisting}
import numpy as np
import matplotlib.pyplot as plt
from analyticalBilliards import Ellipse, Scene, compileScene
from analyticalBilliards.utils import plotScene, plotTrajectory
# Scene: a unit circle (an ellipse with equal semi-axes) under gravity g = 9.8
scene = Scene(g=9.8, solidObjects=[Ellipse(0.0, 0.0, 1.0, 1.0, 0.0)])
# Compile the scene for the OpenMP (CPU) backend
billiard = compileScene(scene, backend="openmp")
# Three particles starting at (0, 0.3) with unit speed and different angles
n = 3
x0, y0 = np.zeros(n), np.full(n, 0.3)
angle = np.linspace(0.3, 1.2, n)
vx0, vy0 = np.cos(angle), np.sin(angle)
# Follow each particle for 200 collisions, saving its state at each one
run = billiard.recordWithIterations(x0, y0, vx0, vy0, iterations=200, save=["x", "y", "vx", "vy"])
# Plot the table and the trajectories
fig, ax = plt.subplots(figsize=(4, 4))
plotScene(scene, ax)    # helpers for plotting
plotTrajectory(ax, run.x, run.y, run.vx, run.vy, resolution=50, g=scene.g, particles=range(n), interval=(0, 200))
\end{lstlisting}

The \texttt{Scene} contains a gravitational acceleration and a reflecting circle, implemented as an \texttt{Ellipse} with equal semi-axes. Three particles start at $(0,0.3)$ with unit speed and different launch angles. The simulation runs in parallel on the CPU with the \texttt{openmp} backend, recording 200 collision states for each particle. The plotting helpers reconstruct the flights from these states using Eq.~\eqref{eq:flight}, making this a very lightweight method of storing trajectories.

\begin{figure}[h!]
    \centering
    \includegraphics[width=0.5\textwidth]{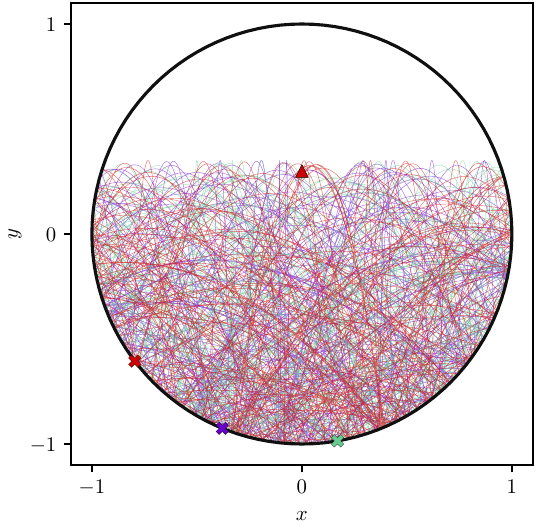}
    \caption{Trajectories of three particles in the gravitational circular billiard. Each color is a trajectory, crosses mark the final positions, and the triangle the initial position.}
    \label{fig:example1}
\end{figure}

Figure \ref{fig:example1} shows the resulting trajectories. Because the particles share the same initial speed and height, they have the same mechanical energy; their maximum attainable height is $y_{\max}=y_0+v_0^2/(2g)\simeq0.35$, consistent with the upper envelope that appears as the superposition of all the trajectories.

The states recorded at the collisions can also be converted, in post-processing, into boundary coordinates to obtain the more classical map \cite{chernovChaoticBilliards2006}. 

A different kind of study uses open tables, where the quantity of interest is the set of initial conditions that leave through an escape region, which is the subject of the next example.

\subsection{Escape basins}\label{sec:basins}

Escape is modeled by assigning labels to absorbing objects through \texttt{basinObjects}. The example uses a circular boundary of radius $R=1$, similar to the previous case, and two short vertical escape-basin segments placed just inside its left and right sides. The circle itself stays closed: the segments sit $0.0013$ units from the side, so a particle reaching them is absorbed just before it would hit the wall.

\begin{lstlisting}
# Similar imports as before
R = 1.0
G = 1.0
TF = 10000.0
# Circle with two exits, modelled as basins 1 and 2
scene = Scene(g=G,
              solidObjects=[Ellipse(0.0, 0.0, R, R, 0.0)],
              basinObjects={1: [LineSegment(-0.9987, -0.05, -0.9987, 0.05)],
                            2: [LineSegment(0.9987, -0.05, 0.9987, 0.05)]})
billiard = compileScene(scene, backend="gpu_openmp")
# Grid of initial positions inside the circle, all with v0=(1, 0)
side = np.linspace(-R, R, 2048)
X, Y = np.meshgrid(side, side)
inside = X**2 + Y**2 < R**2
x0, y0 = X[inside], Y[inside]
# Run the basin simulation
esc = getBasins(billiard, x0, y0, np.ones_like(x0), np.zeros_like(y0), tf=TF)
\end{lstlisting}

The absorbing segments lie at $x=\pm0.9987$ and extend over $-0.05\leq y\leq0.05$. A particle crossing either segment is terminated before the wall reflection. The \texttt{getBasins} call returns the escape label or termination status without storing full trajectories, so this process is lightweight in memory. The initial positions form a $2048\times2048$ grid restricted to the interior of the unit circle, leaving approximately $3.3\times10^6$ trajectories with initial velocity $(v_x,v_y)=(1,0)$.

This problem is well suited to GPU offloading. On the desktop specified in Section~\ref{sec:benchmarks}, the runtime was 1470~s on the \texttt{openmp} CPU backend and 232~s on the \texttt{gpu\_openmp} backend, corresponding to a speedup of approximately 6.3 times. Both runs gave identical escape labels, verified using a hash.

\begin{figure}[h!]
    \centering
    \includegraphics[width=0.5\linewidth]{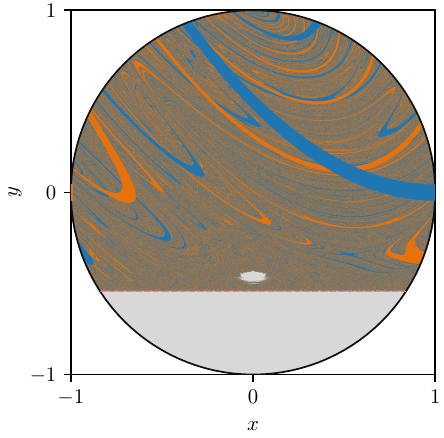}
    \caption{Escape basins for approximately $3.3\times10^6$ initial conditions, with $(v_x,v_y)=(1,0)$ and $t_f=10^4$. Colours identify the two absorbing segments. The dashed line shows the energy threshold for reaching $y=0$.}
    \label{fig:escapeBasins}
\end{figure}

The basins are shown in Fig.~\ref{fig:escapeBasins}. The dashed line marks the limit for escape. A particle starting at height $y_0$ with speed $v_0$ can reach at most the height $y_0 + v_0^2/(2g)$, so it can only reach the holes, at $y \approx 0$, if $y_0 \geq -v_0^2/(2g) = -0.5$. Since all particles start with the same velocity, the figure is a two-dimensional slice of the four-dimensional phase space. This slice of the Birkhoff space was chosen because escape basins in the spatial dimensions alone are easier to visualize for first-time readers.

The two examples so far use a single closed or open table. Portals allow the extension of the framework to periodic tables, which are the subject of the last example.

\subsection{Transport in a periodic Lorentz gas}\label{sec:lorentz}

A \texttt{Portal} pairs an entry segment with an exit segment. When a particle reaches the entry, its position is translated. By using two pairs of parallel portals, in the $x$ and $y$ directions, we can in practice implement periodic boundary conditions, provided that $g=0$.

\begin{figure}[h!]
    \centering
    \begin{subfigure}{0.45\textwidth}
        \centering
        \includegraphics[width=\textwidth]{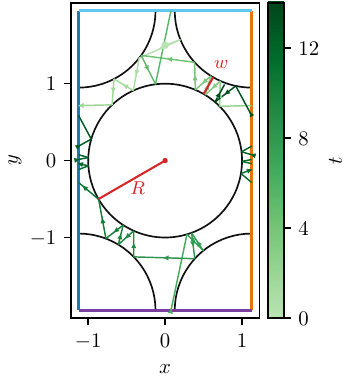}
        \caption{Unit cell with a sample trajectory}
        \label{fig:repsub1}
    \end{subfigure}
    \hfill
    \begin{subfigure}{0.45 \textwidth}
        \centering
        \includegraphics[width=\textwidth]{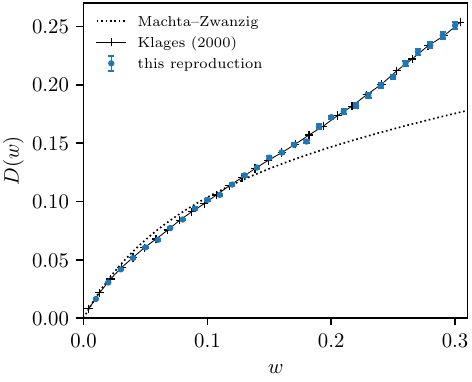}
        \caption{Diffusion coefficient as a function of $w$}
        \label{fig:repsub2}
    \end{subfigure}
    \caption{Periodic Lorentz gas used for comparison with Ref.~\cite{klagesDellago2000}. (a) Unit cell with disks and gap $w$, periodic portal pairs and an example trajectory colored by time. (b) Finite-time diffusion estimates compared with the reference \cite{klagesDellago2000}.}
    \label{fig:repsub}
\end{figure}

We reproduce the periodic Lorentz-gas setup studied by Klages and Dellago \cite{klagesDellago2000}. The scene consists of disks arranged on a triangular lattice with gap $w$, as shown in Figure~\ref{fig:repsub1}. A rectangular computational cell contains a central disk and four quarter disks at its corners, with portal pairs making the periodic boundary conditions. As in the original work~\cite{klagesDellago2000}, the scene can be parametrized with respect to the gap $w$:

\begin{lstlisting}
def half(w):
    return 1.0 + w / 2.0, np.sqrt(3.0) * (1.0 + w / 2.0)

def lorentzScene(w):
    hx, hy = half(w)
    corners = [(hx, hy, np.pi, 1.5 * np.pi), (-hx, hy, 1.5 * np.pi, 2 * np.pi),
               (-hx, -hy, 0.0, 0.5 * np.pi), (hx, -hy, 0.5 * np.pi, np.pi)]
    right = LineSegment(hx, -hy, hx, hy)
    left = LineSegment(-hx, -hy, -hx, hy)
    top = LineSegment(-hx, hy, hx, hy)
    bottom = LineSegment(-hx, -hy, hx, -hy)
    return Scene(
        g=0.0,
        solidObjects=[Ellipse(0.0, 0.0, 1.0, 1.0, 0.0)]
        + [EllipseArc(cx, cy, 1.0, 1.0, 0.0, p0, p1) for cx, cy, p0, p1 in corners],
        portalObjects=[Portal(right, left), Portal(left, right),
                       Portal(top, bottom), Portal(bottom, top)])
\end{lstlisting}

The central circle is represented by an \texttt{Ellipse}, and the corner pieces are \texttt{EllipseArc}. Figure~\ref{fig:repsub1} also shows a trajectory that crosses the cell boundary. The scene structure (objects numbers and types) is unchanged as $w$ varies, allowing the compiled kernel to be reused as described in Section~\ref{sec:implementation}.

Since recorded positions are confined to the unit cell, the unbounded displacement is reconstructed by accumulating the translations associated with each portal crossing, using the recorded \texttt{eventType} column. The \texttt{eventType} and portal determine when to add or subtract the corresponding cell dimension. 

For the simulations, we used $N_p = 3 \times 10^4$ particles for each value of $w$, uniformly distributed in the region outside the discs, with random directions and unit speed $|v_0| = 1$, up to a final time $t_f = 2000$. The diffusion coefficient was evaluated in the same manner as in \cite{klagesDellago2000}, with

\begin{equation}
    D = \lim_{t\to\infty} \frac{\langle |\mathbf{r}(t) - \mathbf{r}(0)|^2 \rangle}{4t}
    \label{eq:einstein}
\end{equation}

The result is shown in Fig. \ref{fig:repsub2}, overlaid with the result of Ref. \cite{klagesDellago2000} and the Machta-Zwanzig random-walk approximation \cite{machtaZwanzig1983},

\begin{equation}
    D_{\mathrm{MZ}}(w) = \frac{w\,(2+w)^2}{\pi\left[\sqrt{3}\,(2+w)^2 - 2\pi\right]}.
    \label{eq:MZ}
\end{equation}

Over all values of $w$ considered, the largest relative deviation from the reference data is $4\%$, making it a valuable tool for simulating this kind of system.

\section{Benchmarks}\label{sec:benchmarks}

All benchmarks ran on a personal desktop with an AMD Ryzen 5 7600, 16 GB of RAM and an NVIDIA RTX 5060 Ti, under Ubuntu 24.04.5.

The choice to use a personal machine was deliberate, as any HPC center would undoubtedly have better performance, either by using a CPU with more cores or a GPU with a smaller penalty for double precision. Consumer or desktop GPUs execute double-precision arithmetic at only $\frac{1}{64}$ of their single-precision throughput, whereas industry-grade GPUs can reach a $\frac{1}{2}$ ratio \cite{nvidia_cuda_guide}.

We measured scene compilation time, trajectory throughput and wall-clock runtime, the I/O impact of recording different numbers of output variables, and the energy drift in long executions.

\subsection{Compilation time}

Compilation cost can increase with the number of scene objects, particularly when code generation and loop optimizations depend on object count. To characterize this process, we built scenes of different sizes and object types, including mixed scenes.

\begin{figure}[h!]
    \centering
    \includegraphics[width=\linewidth]{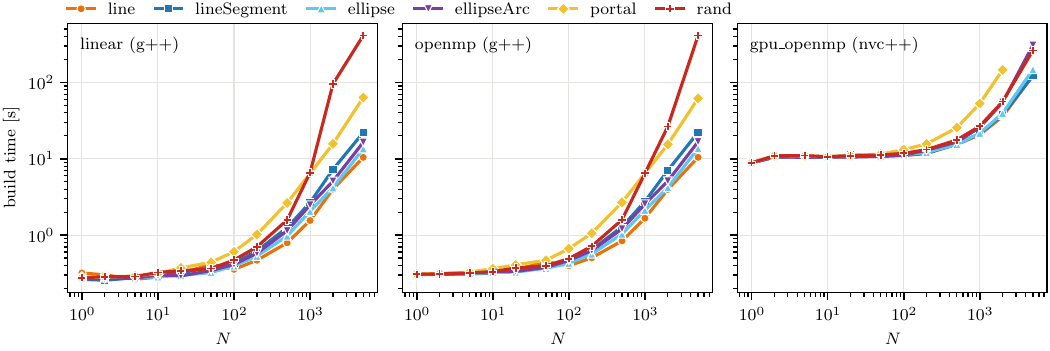}
    \caption{Compilation time versus number of objects (1 to $5\times10^3$) for the three backends and the indicated primitive types; \texttt{rand} denotes mixed-object scenes.}
    \label{fig:compilese}
\end{figure}

Figure \ref{fig:compilese} displays build times for \texttt{linear}, \texttt{openmp} and \texttt{gpu\_openmp} backends, with object counts up to $5\times10^3$. CPU compilation is comparatively fast for small scenes, whereas GPU builds start with a greater fixed overhead. The cost grows with scene complexity for all backends.

\subsection{Throughput and execution time}

Because the computation advances between collision events, performance is reported using two metrics: wall-clock runtime and event throughput, in events per second. The experiments were run with \texttt{recordWithIterations} for the stated number of particles and recorded quantities. 

\begin{figure}[h!]
    \centering
    \includegraphics[width=1.0\textwidth]{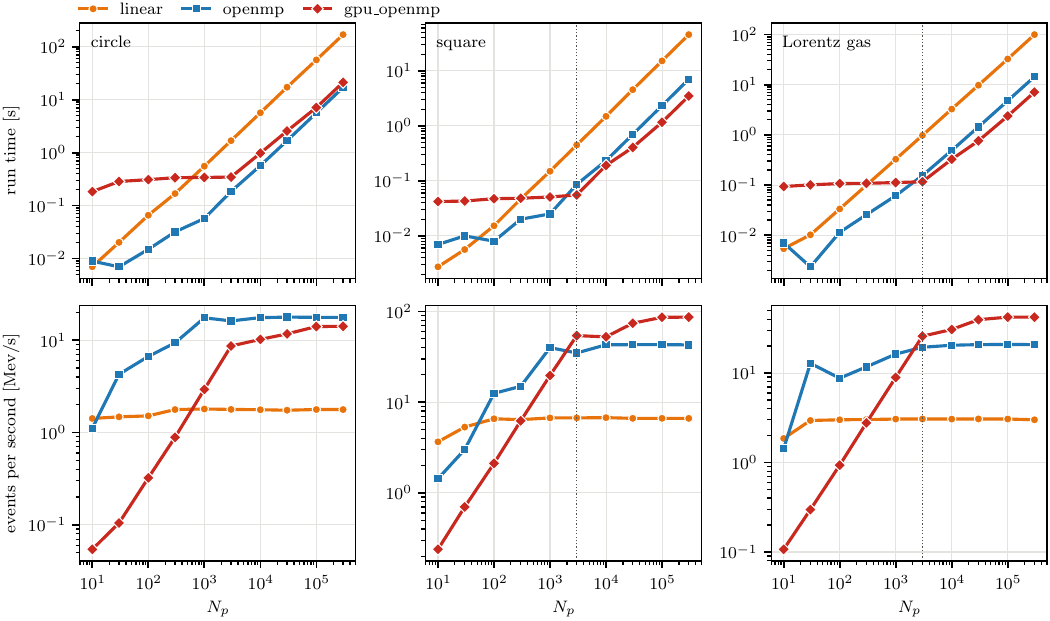}
    \caption{Runtime and collision-event throughput for a circular, square and periodic Lorentz-gas scene versus particle count. $10^3$ events with two output columns recorded.}
    \label{fig:gpu_worth}
\end{figure}

The first row of Fig.~\ref{fig:gpu_worth} shows runtime as the number of trajectories increases; the second row shows event throughput. In the single-ellipse scene, the GPU backend does not outperform the multicore CPU within the tested particle range, whereas OpenMP becomes advantageous over the serial version at comparatively small ensemble sizes.

For the square and periodic Lorentz-gas scenes, GPU offloading becomes favorable at ensemble sizes of roughly $10^3$ trajectories. For $N_P>10^3$ trajectories, the GPU is faster for these two scenes. For the single circle, it never overtakes the multicore CPU within the tested range because each event costs too little to hide the launch and transfer process.

\subsection{I/O}

In heterogeneous execution, data transfers have a bigger impact on the runtime. Here we perform tests to evaluate how the number of recorded state variables changes performance.

\begin{figure}[h!]
    \centering
    \includegraphics[width=0.7\linewidth]{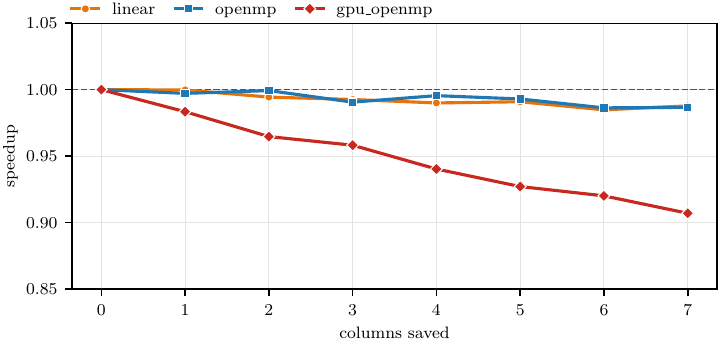}
    \caption{Speedup against number of recorded output variables for three backends, using $8\times10^4$ particles and $10^3$ iterations per particle. The baseline is a run with no events recorded.}
    \label{fig:IO}
\end{figure}

Figure~\ref{fig:IO} displays runtime ratios relative to a run with no recorded variables. For the CPU backends, the measured I/O cost is small over the tested range. On the GPU, increasing the number of recorded variables reduces relative throughput by up to approximately 10\% for 7 columns.

This reinforces that the GPU backend is better suited to low-I/O workloads, such as escape basins, where only the initial and final conditions are relevant, or diffusion, where only $(x,y,\text{evType})$ matter.

For simulations that can exceed device memory (RAM or VRAM), trajectories can be processed in batches and resumed from saved final states. Automated batching and compression are not implemented and are outside the scope of this work, as data-processing strategies are already a rich field.

\subsection{Energy conservation}

The process of solving the system iteratively, finding the polynomial roots, and solving collisions is inherently subject to rounding errors.

\begin{figure}[h]
    \centering
    \includegraphics[width=0.6\linewidth]{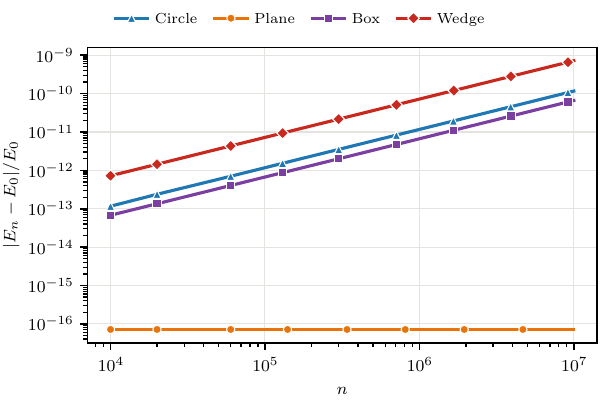}
    \caption{Energy drift for different scenes.}
    \label{fig:energyDrift}
\end{figure}

Figure \ref{fig:energyDrift} displays the relative average energy drift of 100 particles in four scenes: a circle, a horizontal plane, a box without a top, and a wedge of two planes. For a horizontal plane, energy drift does not occur, as it is the only case where $\vec{v}^n = \vec{v}^{n+1}$ after the first iteration, which makes the iteration step stable: the rounding error happens only once. However, for the other cases, such as Circle, Box and Wedge, the velocity vector $\vec{v}$ can change direction such that in general $\vec{v}^n \neq \vec{v}^{n+1}$, and a rounding error appears, as is the case for chaotic motion within the circle.

This leads to accumulating rounding errors, at an average rate of $1.2\times10^{-17}$, $6.6 \times 10^{-18}$ and $7.2 \times 10^{-17}$ per collision, for the Circle, Box and Wedge scenes respectively. Currently, this energy drift is within an acceptable error.

\section{Future extensions}
\label{sec:next}

The current implementation supports two-dimensional scenes with linear and elliptical boundary primitives and elastic reflections. Future extensions could include trajectories of magnetized particles, whose flights follow circular arcs; dissipative collisions (the current code already has a placeholder for restitution, hard-coded as fully elastic, $\epsilon=1$); improvements in energy conservation; and time-dependent objects. 

\section{Conclusions}
\label{sec:conclusions}

AnalyticalBilliards provides an event-driven framework for billiards under uniform acceleration, with algebraic intersection equations for lines and elliptic objects. The Python scene interface is very straightforward to use, with a scene-description approach that currently supports reflecting boundaries, absorbing objects and portals.

The gravitational circular billiard illustrates trajectory generation, a two-exit example classifies approximately $3.3\times10^6$ initial conditions in 232~s on the tested GPU, and a periodic Lorentz-gas calculation produces finite-time diffusion estimates within a maximum reported difference of $4\%$ from published reference data. For sufficiently large ensembles, GPU offloading improves runtime on the tested hardware, whereas smaller or simpler workloads can favor CPU execution.

Separating scene structure from runtime parameters allows repeated parameter sweeps without recompilation as long as the list of primitive types remains unchanged, making it a very efficient framework for parameter sweeps and very large simulations.

The current scope is limited to two-dimensional tables assembled from supported primitives and driven by a single uniform acceleration. Numerical collision times are subject to floating-point and root-finding errors, which were evaluated.

Possible extensions include magnetic flight arcs, additional force fields and more general boundary representations. For the present software, the most immediate step toward wider scientific use is the implementation of time-dependent boundaries.

\bibliographystyle{elsarticle-num}
\bibliography{refs}

\end{document}